%% file: main.tex
\documentclass[conference,10pt,letterpaper]{IEEEtran}
\IEEEoverridecommandlockouts
\usepackage{cite}
\usepackage{amsmath,amssymb}
\usepackage{graphicx}
\usepackage{booktabs}
\usepackage{xcolor}
\usepackage{url}
\usepackage{xspace}
\newcommand{\MethodName}{Cardea\xspace}
\newcommand{\takeaway}[2]{\par\smallskip\noindent\fbox{\parbox{\dimexpr\columnwidth-2\fboxsep-2\fboxrule}{\textbf{Takeaway #1.} #2}}\par\smallskip}
\begin{document}
\pagestyle{plain}
\title{Thrashing in the KV Cache: Load Control for Multi-Agent LLM Serving}
\author{\IEEEauthorblockN{Reza Sajjadinasab, Xiteng Yao, Martin Herbordt}\IEEEauthorblockA{Department of Electrical and Computer Engineering, Boston University, Boston, MA, USA}\thanks{This work has been submitted to the IEEE for possible publication. Copyright may be transferred without notice, after which this version may no longer be accessible.}}
\maketitle
\thispagestyle{plain}
\begin{abstract}
\input{sections/abstract}
\end{abstract}
\vspace{-0.5\baselineskip}
\input{sections/intro}
\input{sections/background}
\input{sections/method}

\input{sections/results}

\input{sections/results2}

\input{sections/related}
\input{sections/conclusion}
\section*{Acknowledgment}
We used AI tools to paraphrase sentences, edit figures and assist with coding. The authors reviewed all AI-assisted output and take full responsibility for the content of this paper.

\bibliographystyle{IEEEtran}
\bibliography{refs}
\end{document}

%% file: sections/abstract.tex
Within a year, agentic traffic has grown from a minority to most of the tokens served on large language model (LLM) platforms.
A client handles each user request by sending several calls to an LLM. Together, these calls form a multi-agent task.
A planner call divides the work among parallel worker calls, and a final call combines their outputs.
The serving engine, vLLM, stores each call's attention keys and values in GPU memory. These form the key-value (KV) cache.
When the KV cache runs out, vLLM preempts a running call and frees its KV cache. vLLM must later recompute the discarded cache, which delays final calls.
To address this, prior work modifies the serving engine to reorder calls by priority, but this does not reduce the memory that tasks in flight need.
Other work bounds how many agents run at once (admission). However, we found no study comparing per-call priority and admission on multi-agent tasks, whose final call must wait for all worker calls.
Our key insight is that where a task waits matters under KV-cache pressure. A task in flight holds KV cache and needs even more for its final call, while one waiting at the client holds none.
In this paper, we compare four knobs on unmodified vLLM, including both remedies. We also introduce \MethodName, which caps the number of tasks in flight based on the KV cache size and each task's KV footprint, the cache space the task needs.
Under bursty arrivals with 2~GiB of KV cache, we compare \MethodName with first-come, first-served (FCFS) scheduling. \MethodName raises the share of tasks meeting all latency targets by an average of 20.5 percentage points across eight workload seeds. %
\MethodName cuts vLLM's preemptions by 97\%, so a task in flight spends up to 39\% less time inside vLLM.
We will release the code for \MethodName and our load generator.\looseness=-1

%% file: sections/intro.tex
\section{Introduction}\label{sec:intro}

Agentic applications, in which a large language model (LLM) plans the work and issues further calls, now produce a large and fast-growing share of LLM serving traffic.
Within one year, the agentic share of the tokens served by OpenRouter, a router across many model providers, grew from a minority to a majority~\cite{openrouter2026state}.
Many of these applications handle each user request as a task. A planner call divides the work among parallel worker calls, and a final call combines their outputs~\cite{hadfield2025multiagent,vllm2026agentx}.
We call this a multi-agent task.
The user waits for the whole task.
The final call must wait for the slowest worker, which amplifies tail latency~\cite{dean2013tail}.

\begin{figure}[t]
\centering %
\includegraphics[width=\columnwidth]{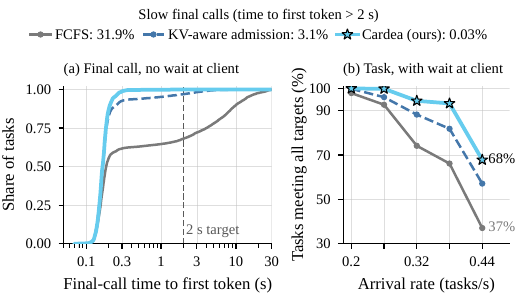}
\caption{\textbf{Making new tasks wait outside vLLM reduces slow final calls.}
(a)~With \MethodName, all but 2 of 6,519 final calls meet the 2~s target. (b)~Including the wait at the client, \MethodName has more tasks meeting all targets than FCFS at every rate. At the highest rate, 68\% of tasks meet all targets with \MethodName, compared with 37\% under FCFS. 2~GiB KV cache.}
\label{fig:teaser}
\end{figure}

The final call also needs the most memory, and it needs it last.
Its prompt carries the prefix shared by all calls in the task, the plan and all worker outputs.
A serving engine such as vLLM stores the key-value (KV) cache of all running calls in one shared, fixed-size region of GPU memory~\cite{kwon2023efficient}.
Agentic applications fill the KV cache faster, because their tasks hold several times as much KV cache as single-call requests~\cite{kim2026cost}.

When the KV cache runs out, vLLM preempts running calls, freeing their memory at once and recomputing their prompts later~\cite{kwon2023efficient}.
We create this pressure with a 2~GiB KV cache.
We also send tasks in bursts, as in real traffic~\cite{wang2025burstgpt}, and keep vLLM's default first-come, first-served (FCFS) order.
Pooling tasks across the tested bursty arrival rates, we find that 31.9\% of final calls take more than 2~s to produce their first token under FCFS (Fig.~\ref{fig:teaser}). %

By default, vLLM schedules calls independently and does not know which calls belong to the same task~\cite{lin2024parrot}.
Program-aware schedulers such as Agentix set each call's priority based on its program's progress~\cite{luo2026agentix}. Reordering changes which call waits, not how much memory the tasks in flight (started, not finished) hold. These schedulers also require a modified engine.
Admission controllers such as MARS and CONCUR instead use KV-cache usage to limit how many agents run at once~\cite{wang2026mars,chen2026concur}. MARS attributes most of its gain to limiting the number of active agents, not to ordering calls.
However, this evidence comes mainly from agents that send one call at a time. We found no study comparing the two remedies on multi-agent tasks, whose final call joins worker outputs (Table~\ref{tab:related}).\looseness=-1
\begin{table}[t]
\caption{\textbf{Each related study covers part of our setting.} Among these studies, only ours compares admission by KV-cache usage with per-call priority in unmodified vLLM and measures final-call latency for multi-agent tasks.}
\label{tab:related}
\centering
\footnotesize
\setlength{\tabcolsep}{3pt}
\begin{tabular}{@{}lccccc@{}}
\toprule
 & Multi-agent & Unmod. & KV & vs.\ vLLM & Final \\
Work & tasks & engine & adm.\ & priority & call \\
\midrule
\multicolumn{6}{@{}l}{\emph{Admission outside the engine}} \\
MARS~\cite{wang2026mars} & $\circ$ & $\times$ & \checkmark & $\circ$ & $\times$ \\
CONCUR~\cite{chen2026concur} & $\times$ & \checkmark & \checkmark & $\times$ & $\times$ \\
SALT~\cite{dai2026salt} & $\times$ & \checkmark & \checkmark & $\times$ & $\times$ \\
CARTA~\cite{shi2026carta} & $\times$ & $\times$ & \checkmark & $\circ$ & $\times$ \\
DRR~\cite{feng2026decoupling} & $\times$ & \checkmark & $\circ$ & $\times$ & $\times$ \\
Varshney and Kotra~\cite{varshney2026tasklevel} & \checkmark & \checkmark & $\circ$ & $\times$ & $\times$ \\
\addlinespace[2pt]
\multicolumn{6}{@{}l}{\emph{Call ordering inside a modified engine}} \\
Justitia~\cite{yang2025justitia} & \checkmark & $\times$ & $\circ$ & $\times$ & $\times$ \\
Agentix~\cite{luo2026agentix} & \checkmark & $\times$ & $\times$ & $\times$ & $\times$ \\
TokenCake~\cite{bian2025tokencake} & \checkmark & $\times$ & $\circ$ & $\times$ & $\circ$ \\
\midrule
\textbf{This paper} & \checkmark & \checkmark & \checkmark & \checkmark & \checkmark \\
\bottomrule
\end{tabular}
\par\vspace{2pt}
\parbox{\columnwidth}{\footnotesize \checkmark~yes, $\circ$~partly, $\times$~no.}
\end{table}

Modifying vLLM has a lasting cost. An engine fork must be rebased when upgrading vLLM, and such systems run to thousands of lines, as in MARS and SLOs-Serve~\cite{wang2026mars,chen2025slosserve}.
Some operators also reach vLLM only through a serving platform, where they control just their calls and engine flags.
Either way, the operator is left with engine flags and the client, the program that sends a task's calls and can read vLLM's KV-cache usage and preemption counts.

Without changing vLLM or adding capacity, an operator can turn four knobs at launch, per call or per task.
First, engine flags are set at launch, and vLLM's tuning guide suggests adjusting them under KV-cache pressure~\cite{vllm2026optimization}.
Second, the client can set a priority on each call, as NVIDIA Dynamo does to pass hints from agents to the engine~\cite{nvidia2026dynamo}.
Third, online rule selection chooses a priority rule at run time, since prior work finds the best rule can change with load~\cite{sidik2026ewsjf}.
Fourth, admission makes new tasks wait at the client, much as recent proxies limit sessions~\cite{dai2026salt}. We test two forms of it. KV-aware admission adapts a cap on tasks in flight to KV-cache usage like CONCUR. The other is a cap set by a sizing rule that we design below.
For multi-agent tasks, it remains unclear how waiting at the client affects the final call and how admission's cost compares with that of the other knobs. Operators therefore lack guidance on which knob to turn first.

Work beyond the KV cache size must wait somewhere. Without admission, it waits inside vLLM, where every task starts on arrival and its calls queue or are preempted.
Our key insight is that where a task waits matters under KV-cache pressure, because every task in flight adds to the memory demand that gets final calls preempted, while a task waiting at the client adds none.
Building on it, we design \MethodName. Once the number of tasks in flight reaches a cap, it makes each new task wait at a gate in the client before its planner call. \MethodName sets this cap from the KV cache size and each task's footprint.

To test the insight, we characterize the four knobs with vLLM's default KV cache and a 2~GiB cache.
We set three latency targets, 2~s to the first token of the final call, 0.1~s per output token and 60~s per task, and measure the share of tasks meeting all three.
Under bursty arrivals with the 2~GiB cache, \MethodName raises this share by an average of 20.5 percentage points over FCFS across eight seeds.
The 95\% confidence interval (CI) of this gain is 17.3 to 23.6 points.
\MethodName also removes 97\% of vLLM's preemptions. %

Beyond this share, \MethodName lets vLLM serve higher arrival rates within the targets.
\MethodName passes 28 of the 40 load points (five rates on each of eight seeds), against 11 for FCFS.
Including the wait at the gate, a larger share of tasks meets all targets with \MethodName than with FCFS at every tested rate (Fig.~\ref{fig:teaser}b).

We make three contributions.

\begin{itemize}

\item An explanation of why where a task waits matters under KV-cache pressure (Q1 and Q5 in Section~\ref{sec:results}).

\item A characterization of four knobs on unmodified vLLM, which shows why engine flags, vLLM's per-call priority and online rule selection from prior work fall short once KV-cache pressure makes the final call the bottleneck (Q1 to Q4 in Section~\ref{sec:results}).

\item \MethodName, a cap on tasks in flight on unmodified vLLM, set by a sizing rule from each task's footprint, with KV-aware admission as an optional layer. We evaluate \MethodName across cache sizes, two larger models, setup variants and target sets, and explain its mechanism (Q5 in Section~\ref{sec:results}).

\end{itemize}

%% file: sections/background.tex
\section{Background}\label{sec:bg}

\label{sec:bg-tasks}\noindent\textbf{Multi-agent tasks.} Each task we study runs in three stages.
The planner call comes first and decides the subtasks.
Several worker calls then run in parallel on those subtasks~\cite{kim2024llmcompiler}.
The final call starts only when every worker call has finished, just as a lead agent waits for its subagents~\cite{hadfield2025multiagent}.

The final call can require more new blocks of KV cache (KV blocks) than any other call of its task, and it needs that memory last.
The final call's prompt adds the plan and all worker outputs to the prefix shared by all calls in the task, so the final call's prompt is the task's longest.
When the final call reaches vLLM, other tasks in flight hold KV blocks for their running calls.
Waiting and preempted calls currently hold no KV blocks. They will need blocks when they run, as will each task's final call.
With prefix caching enabled by default, vLLM can reuse prefix blocks from finished calls. These blocks count as free because vLLM can evict them~\cite{vllm2026engineargs,zheng2024sglang}.
Therefore, every task in flight adds to the demand for the free blocks the final call needs, while a task still waiting at the client adds none.\looseness=-1

\label{sec:bg-vllm}\noindent\textbf{KV cache and scheduling in vLLM.} vLLM stores the KV cache of each running call in fixed-size blocks of 16 tokens~\cite{kwon2023efficient}.
A call joins the running batch only if KV blocks are available and the number of running calls is below \texttt{max\_num\_seqs}, the sequence limit. Otherwise, it waits in vLLM's waiting queue~\cite{vllm2026engineargs}.\looseness=-1

When the KV cache has no free block left, vLLM preempts a running call (Fig.~\ref{fig:design}c)~\cite{kwon2023efficient}.
Preemption frees the call's blocks, and vLLM later recomputes them.
Repeated preemption is known as KV cache thrashing, after the thrashing of paged virtual memory~\cite{denning1968thrashing}.
In a task, a preempted worker call delays the final call, and a preempted final call delays the whole task.

vLLM serves its waiting queue in FCFS order by default, or by a per-call priority when launched with \texttt{--scheduling-policy priority}~\cite{vllm2026engineargs}.
Under the priority policy, a call with a smaller integer \texttt{priority} value is scheduled first.
Under priority scheduling, vLLM preempts the running call with the largest priority value. Under FCFS, it preempts the most recently scheduled call.

%% file: sections/method.tex
\section{Characterization Methodology}\label{sec:method}

\begin{figure*}[t]
\centering
\includegraphics[width=\textwidth]{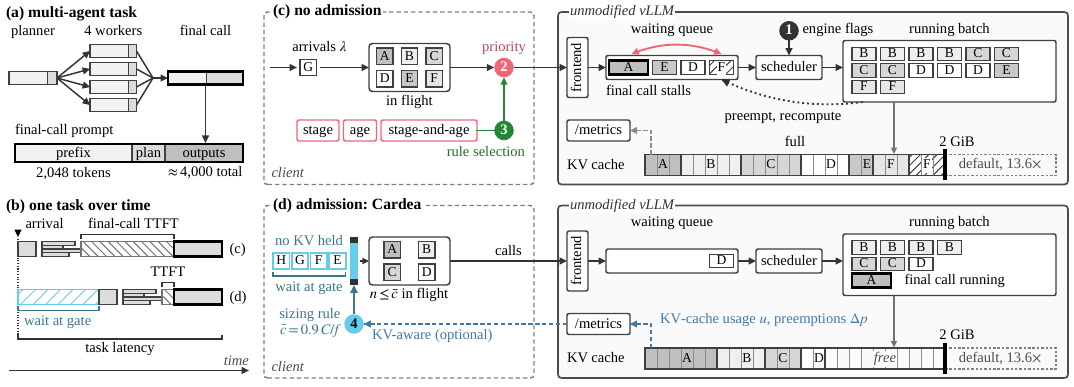}
\caption{\textbf{Tasks at the gate hold no KV blocks.}
Without admission (c), tasks in flight fill the KV cache and a final call stalls, while \MethodName (d) makes new tasks wait at the gate once the number of tasks in flight reaches the cap $\bar c$.}
\label{fig:design}
\end{figure*}

\label{sec:setting}\noindent\textbf{Problem setting, knobs and questions.} We model a single GPU that runs unmodified vLLM with a KV cache of $C$ tokens and serves tasks that arrive at rate $\lambda$.
The wait at the gate of task $j$ starts at its arrival time $a_j$ and lasts until the client sends its planner call.
This wait is zero unless the client delays the task.
Fig.~\ref{fig:design}a shows a task's calls and prompt lengths, and Fig.~\ref{fig:design}b shows its timeline with and without admission.

Fig.~\ref{fig:design} marks where each of the four numbered knobs acts.
Engine flags, per-call priority and online rule selection act on calls.
Only admission acts on whole tasks, since it bounds how many tasks have started and not finished.

We judge each policy against three latency targets. They bound the time to the first token of the final call, the time per output token of all calls and the latency of the whole task.
For task $j$, the final-call time to first token (TTFT), $F_j$, is the time from the end of its last worker call to the first token of its final call. The first target bounds the 99th percentile (P99) of $F_j$ over all tasks.
This target fits applications that show the workers' progress, where the user waits for the answer once the work is done.
Final-call TTFT thus excludes the wait at the gate and isolates stalls inside vLLM.
The second bounds the P99 time per output token (TPOT) over calls of all stages, so a policy cannot speed up one stage by slowing the others.
The third target bounds the 95th percentile (P95) of task latency $L_j$. We measure $L_j$ from arrival $a_j$ to the task's last token, excluding the tool pause (time in external tools), which no policy changes.
Task latency thus counts the wait at the gate, so no policy can hide waiting by moving it.

Goodput is the highest arrival rate at which all three targets hold and at least 95\% of the arriving tasks finish.
The completion condition keeps a policy from raising goodput by dropping work~\cite{wang2024revisiting}.
The goodput is \begin{equation}
\begin{aligned}
G=\max\{\lambda :\;& P_{99}(F_j)\le\theta_F,\; P_{99}(\mathrm{TPOT})\le\theta_T,\\
& P_{95}(L_j)\le\theta_L,\; \rho\ge 0.95\},
\end{aligned}
\label{eq:goodput}
\end{equation} where $\theta_F$, $\theta_T$ and $\theta_L$ are the three targets and $\rho$ is the share of arriving tasks that finish.
Our standard targets are 2~s, 0.1~s and 60~s, and Table~\ref{tab:setup} adds loose and tight sets to test sensitivity.
The first two follow common interactive-serving goals of a first token within seconds and about 100~ms per output token. We set the 60~s task-latency target for this study. Because admission trades stalls inside vLLM for waits at the gate counted in task latency, Section~\ref{sec:results} also tests task-latency targets from 30 to 120~s.

With these metrics, Section~\ref{sec:results} answers five questions in the order an operator would try the knobs.
Q1 asks which target limits FCFS goodput, and Q2 to Q4 ask whether engine flags, per-call priority or online rule selection help.
Q5 asks what admission at the client gains and costs.

\label{sec:workload}\noindent\textbf{Workloads, load and KV-cache pressure.} To answer these questions on a known workload, our load generator builds every task from synthetic token IDs, so every policy serves the same work. Every call of every task starts with the same 2,048-token prefix, as with a shared system prompt.

Each task runs a planner call, a tool pause, four worker calls and a final call. The planner call adds 512 prompt tokens and generates 200 tokens. We draw the tool-pause duration~\cite{yao2023react} from a lognormal distribution with a median of 1~s and a log-scale spread $\sigma$ of 1.0. We cap the pause at 60~s.
Each of the four worker calls then receives the planner's prompt and output plus 256 tokens of its own. We draw each worker's output length from a lognormal distribution with a median of 300 tokens and $\sigma=0.4$. We clip this number to the range of 64 to 800 tokens.
The final call receives the planner's prompt and output plus all worker outputs, about 4,000 tokens in all. It then generates 400 tokens.

Tasks arrive open-loop, independent of completions, because real users do not wait for one another and closed-loop load hides overload~\cite{schroeder2006open}.
The flag and priority studies draw the gaps between arrivals from a gamma distribution with a coefficient of variation (CV) of 1.5, burstier than Poisson.
The rule-selection and admission studies add two-phase bursts (Table~\ref{tab:setup}), because real LLM traffic is bursty~\cite{wang2025burstgpt}.

To create KV-cache pressure, we limit vLLM's KV cache to 2~GiB and leave the model weights and compute unchanged.
This cache holds 37,440 tokens of Qwen2.5-7B-Instruct~\cite{qwen2024qwen25}, compared with 510,976 tokens in the default cache (13.6 times as many). %
We measured the KV footprint, the tokens in the KV cache per task whose calls vLLM is running. Every 15~s, under every policy, the client divides the tokens in vLLM's KV cache by the tasks in flight, scaled by the share of calls that vLLM reports as running. An operator can measure it the same way before deploying the cap. With the cache at least 85\% full or after a preemption, the median 7B footprint on the calibration seeds was 2,014 tokens. %
Tasks share the cached prefix and hold blocks only for running calls, so the 2~GiB cache holds about 18 tasks. %
Without an emulated cache limit, two 14B models, Qwen2.5-14B-Instruct (Qwen 14B) and phi-4, experience KV-cache pressure with vLLM's default cache. At the lowest rate tested for each model, median task latency is 26.6~s for the 7B model, 57.7~s for Qwen 14B and 53.3~s for phi-4. We scale the 7B model's 60~s task-latency target in proportion to these medians, to 130~s for Qwen 14B and 120~s for phi-4. Each target thus allows the same slowdown over a lightly loaded task, and the TTFT and TPOT targets are unchanged.\looseness=-1

\label{sec:controllers}\noindent\textbf{Client-side controllers.} Starting from vLLM's defaults, we vary one engine flag at a time and test seven settings (Table~\ref{tab:flags}).
We vary the sequence limit (\texttt{max\_\allowbreak{}num\_\allowbreak{}seqs}), the batch token limit (\texttt{max\_\allowbreak{}num\_\allowbreak{}batched\_\allowbreak{}tokens}) and the long-prefill limit (\texttt{long\_\allowbreak{}prefill\_\allowbreak{}token\_\allowbreak{}threshold}). We also turn off chunked prefill and prefix caching.
We also test the flags on single-call chat and long-document workloads (Table~\ref{tab:setup}), where only TTFT P99 and TPOT P99 apply.

The second knob, per-call priority, sets each call's priority with one of three rules that read the state of its task.
Stage priority serves final calls first and planner calls last to favor completion of tasks in flight.
Age priority serves the oldest task first, and stage-and-age priority orders by stage and breaks ties by age.
For comparison, our FCFS baseline assigns the same priority to all calls under the priority policy.
With the 2~GiB cache, this baseline matched vLLM's default FCFS policy within 1.1\% in goodput. %

Three client-side policies act every 15~s. They are online rule selection, latency-triggered admission and KV-aware admission. We call this interval the control period.
Each period, the client reads two metrics from vLLM. These are the fraction of the KV cache in use, $u$, and the number of preemptions since the previous reading, $\Delta p$.
Every 0.5~s, the client counts calls that have been sent but have yet to receive their first token. It averages these counts over the period to obtain $\bar q$.

Online rule selection picks one of FCFS and the three rules above per period by discounted Thompson sampling~\cite{raj2017taming}. It keeps one Beta posterior per rule for each of three ranges of $\bar q$, with a decay of 0.9 per period.
A task that meets all three targets rewards the rule and range active when its final call was sent.
Online rule selection either starts without prior workload observations or uses 20 pseudo-observations per rule from the priority study~\cite{zhang2019warm} as a warm start. Greedy selection always takes the rule these estimates rank highest.

Both admission controllers make each new task wait at a gate in the client. They compare the number of tasks in flight, $n$, with a cap $c$.
A task is in flight from when its planner call is sent until its final call ends. A waiting task enters once $n<\lfloor c\rfloor$.
The gate precedes the planner call, the first call to need KV blocks.
A task waiting at the gate thus holds none (Fig.~\ref{fig:design}d).
Both controllers start at $c=16$ and update $c$ every period using a variant of additive increase and multiplicative decrease~\cite{chiu1989analysis}.
They increase $c$ only when the cap binds (condition $D$). This means a task is waiting at the gate or $n\ge\lfloor c\rfloor-1$.

Latency-triggered admission reduces the cap in response to delay, as classic overload controllers do~\cite{welsh2003adaptive}.
It cuts the cap when $\bar q>4$, or when the period's 90th-percentile TPOT exceeds 0.08~s.
Each cut multiplies $c$ by 0.7, with a floor of 2. Otherwise, $c$ grows by one whenever $D$ holds.

KV-aware admission uses the same gate but cuts the cap only on the pressure signal $P$.
Signal $P$ holds if a preemption occurred since the last reading ($\Delta p>0$). It also holds if KV-cache usage is at least 0.9 and $\bar q>4$.
Under pressure, the cap $c$ drops to 70\% of the smaller of $c$ and $n$, with a floor of 2.
Without pressure, a binding cap increases by one task. If usage is below 0.75, it also increases by 25\% of its previous value.
Eq.~(\ref{eq:kvaimd}) summarizes this update, \begin{equation}
c \leftarrow
\begin{cases}
\max\bigl(2,\; 0.7\min(c, n)\bigr) & \text{if } P,\\
1.25\,c + 1 & \text{else if } D \wedge u < 0.75,\\
c + 1 & \text{else if } D,\\
c & \text{otherwise.}
\end{cases}
\label{eq:kvaimd}
\end{equation}

\MethodName uses the same gate but sets its cap by our sizing rule, $\bar c=0.9C/f$. Here $C$ is the KV cache size in tokens and $f$ is the estimated KV footprint per task, including the final call. The factor 0.9 leaves 10\% headroom in the sizing rule.
We use the median footprint for $f$ and chose the headroom on two 7B calibration seeds to reproduce a hand-set cap of 16 (Fig.~\ref{fig:policies}). The same rule then sets the caps for other cache sizes and models (Table~\ref{tab:rule}). Both 14B footprints come from FCFS runs, for phi-4 before any \MethodName run.
\begin{table}[t]
\centering
\caption{\textbf{One sizing rule sets every cap.} $C$ is the KV cache size and $f$ the median footprint, both in tokens.}
\label{tab:rule}
\footnotesize
\setlength{\tabcolsep}{3pt}
\begin{tabular}{@{}llrrrr@{}}
\toprule
Model & Cache & $C$ & $f$ & $0.9C/f$ & Cap \\
\midrule
Qwen2.5-7B-Instruct & 1~GiB & 18,720 & 2,014 & 8.4 & 8 \\
Qwen2.5-7B-Instruct & 2~GiB & 37,440 & 2,014 & 16.7 & 16 \\
Qwen2.5-7B-Instruct & 4~GiB & 74,880 & 2,014 & 33.5 & 33 \\
Qwen2.5-7B-Instruct & 8~GiB & 149,760 & 2,014 & 66.9 & 66 \\
Qwen2.5-14B-Instruct & default & 70,144 & 2,009 & 31.4 & 31 \\
phi-4 (14B) & default & 72,064 & 1,983 & 32.7 & 32 \\
\bottomrule
\end{tabular}
\end{table}
When tasks have different numbers of workers (mixed fan-out), \MethodName weights each task by its KV footprint relative to that of a four-worker task. Since a task holds a fixed part for its planner and a part for each worker, a task with eight workers counts as about 1.8 tasks.
Table~\ref{tab:caps} and Fig.~\ref{fig:capsize} then test the rule.\looseness=-1 %

To test the effect of starting at 16, we initialize KV-aware admission at a non-binding cap of $c=1{,}000$ (``no initial cap'').
A third variant, KV-aware admission (ceiling start), begins at $\bar c$ and never exceeds $1.25\bar c$. Every 15~s, the controller updates its estimate of $f$ from the mean token count of completed tasks, unlike Table~\ref{tab:rule}. It gives the initial footprint estimate the weight of five completed tasks.
Unless otherwise stated, KV-aware admission starts at 16.

\label{sec:goodput}\noindent\textbf{Goodput and per-task metrics.} For each policy and cache size, we estimate goodput from the five arrival rates tested per seed, each a load point, following DistServe's definition for single-call requests~\cite{zhong2024distserve}.
For gamma arrivals, we chose rates around the point where a latency target first fails. %
At each load point, we exclude a 15~s warm-up that precedes its window (Table~\ref{tab:setup}).
A task still unfinished 120~s after the window ends counts as failed. A load point passes if all three targets hold and at least 95\% of tasks finish.
At each load point, we divide each tail latency by its target and take the logarithm of the largest ratio. We estimate goodput as the nominal rate at which this value crosses zero (Table~\ref{tab:setup}). We interpolate between the last passing load point and the first failing one using these log ratios.
We use the first failure even when a higher rate passes. As a result, five estimates in Fig.~\ref{fig:policies} are conservative for admission policies under the standard targets. %

A single slow task can determine a tail percentile at one load point. We therefore also report two per-task shares, pooling each policy's tasks across load points.
The first is the share of tasks that finish and meet all three targets. For each task, we use its final-call TTFT, the largest TPOT among its calls and its task latency.
Failed tasks count as misses, including tasks whose final call was dropped by a client connection error. In the main results, these errors affected at most 3 calls per policy, including FCFS, out of tens of thousands of calls.
The second, the share of slow final calls, is the share of tasks whose final call takes more than 2~s to produce its first token.

\begin{table}[t]
\caption{\textbf{Setup of each study.} Rates are nominal tasks per second.} %
\label{tab:setup}
\centering
\footnotesize
\setlength{\tabcolsep}{3pt}
\begin{tabular}{@{}llllll@{}}
\toprule
 & & \multicolumn{2}{c}{Nominal rates (tasks/s)} & & Window \\
\cmidrule(lr){3-4}
Study & Arrivals & 2~GiB & default & Seeds & (s) \\
\midrule
Flags$^{a}$, priority & gamma & 0.2--0.65 & 0.4--1.25 & 1, 2 & 150 \\
Rules, admission & bursty & 0.20--0.44 & 0.45--0.85 & 3, 4 & 240 \\
Workloads, caps$^{b}$ & bursty & 0.06--0.56 & 0.45--0.85 & 5--12 & 480 \\
14B models$^{c}$ & bursty & -- & 0.15--0.46 & 5--12 & 480 \\
\midrule
\multicolumn{6}{@{}l}{KV cache, 2~GiB (37,440 tokens) or default (510,976 tokens)} \\ %
\multicolumn{6}{@{}l}{Gamma CV 1.5; bursty alternates 45~s at 0.5$\times$ and 75~s at 1.5$\times$ rate} \\
\multicolumn{6}{@{}l}{(mean 1.125$\times$ the nominal rate); sharp bursts, 80~s at 0.25$\times$, 40~s at 2.5$\times$} \\
\multicolumn{6}{@{}l}{Targets in s (final TTFT P99, TPOT P99, task P95)} \\
\multicolumn{6}{@{}l}{standard 2, 0.1, 60; loose 5, 0.15, 90; tight 1, 0.06, 40} \\
\bottomrule
\end{tabular}
\par\vspace{2pt}
\parbox{\columnwidth}{\footnotesize $^{a}$Also single-call chat and long-document workloads, with Poisson arrivals and 90 and 180~s windows, respectively. $^{b}$Figs.~\ref{fig:teaser}, \ref{fig:mechanism}, \ref{fig:generality} and~\ref{fig:capsize} and Table~\ref{tab:caps}, with 1 to 8~GiB caches. Seeds 3 and 4 are the calibration seeds, and 5 to 12 are held out. Table~\ref{tab:caps} and Fig.~\ref{fig:capsize} use seeds 5 to 7. Each Fig.~\ref{fig:generality} setting uses 1 to 4 of the held-out seeds (Main and Qwen 14B, 8). $^{c}$Default KV cache.}
\end{table}

\label{sec:setup}\noindent\textbf{Setup, pairing and statistics.} Each experiment tests all variants of one study for a single seed on one L40S GPU running vLLM 0.35~\cite{vllm2026software}. We use the default flags unless varied in the study and set the 2~GiB cache with \texttt{--kv-cache-memory-bytes}.
A seed is one random draw of arrival times and prompt lengths, so comparisons pair variants that saw identical arrivals.
We offset token IDs for each variant, so no variant can reuse another variant's prefix cache.
Because arrivals differ across studies, we compare a knob only with the FCFS run of its own study.
We fix the output length of each call and set the temperature to 0.

We measured the cap's KV footprint on two calibration seeds, kept apart from the eight held-out seeds of the main results. The other studies use a subset of seeds, listed in Table~\ref{tab:setup}. A load point has 66 to 243 tasks under bursty arrivals with the 2~GiB cache in the main results. %
We compute percentile bootstrap CIs using 2,000 resamples of the paired per-seed gains.\looseness=-1

Near the point where a latency target first fails, goodput of admission and priority policies varies by about one grid step, the gap between tested rates, which is 0.06~tasks/s for the 2~GiB cache under bursty arrivals. %
We therefore treat goodput changes below that step as noise and rely on the per-task shares, which pool 751 tasks per policy. %

%% file: sections/results.tex
\section{Characterization Results}\label{sec:results}

Under bursty arrivals with the 2~GiB cache, \MethodName raises mean goodput by 69\% over FCFS. It passes 28 of 40 load points, compared with 11 for FCFS (Fig.~\ref{fig:mechanism}c). %

\begin{figure}[t]
\centering %
\includegraphics{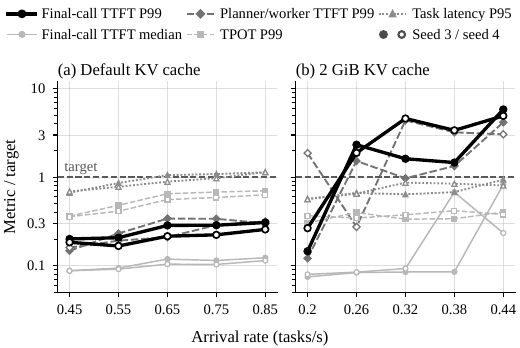}
\caption{\textbf{KV-cache pressure makes the final call the bottleneck.} Bursty arrivals.
With the default cache (a), only task latency P95 exceeds its target at the highest rates. At 2~GiB (b), only final-call TTFT P99 misses a target, exceeding TTFT P99 for planner and worker calls at 9 of 10 load points.}
\label{fig:bottleneck}
\end{figure}

\label{sec:q1}\noindent\textbf{Where the bottleneck moves (Q1).} KV cache size determines which latency target limits FCFS goodput (Fig.~\ref{fig:bottleneck}). %
With the default KV cache, task latency P95 is the first target FCFS misses, and no call is preempted. %
Up to 150 calls run in the same decode step, which suggests that GPU compute limits goodput. %
With the 2~GiB cache, in contrast, every FCFS failure comes from final-call TTFT P99 alone. %
At the failing load point shown in Fig.~\ref{fig:mechanism}a, KV-cache usage approaches 100\% and vLLM preempts calls. %
Here the KV cache size limits goodput (\emph{memory-bound regime}). %

In the memory-bound regime, stalls raise the upper tail of the final-call TTFT distribution (Fig.~\ref{fig:bottleneck}b). %
The final call needs the most free KV blocks when they are scarcest, and it may wait in vLLM's queue or be preempted after it starts.

\takeaway{1}{Under KV-cache pressure, the limit on goodput moves from compute to the KV cache size. Final-call TTFT P99 is the first metric to exceed its target, because the final call needs the most KV blocks and needs them last.} %

\begin{table}[t]
\centering %
\caption{\textbf{Most flag changes have little effect on multi-agent goodput.}}
\label{tab:flags}
\footnotesize
\setlength{\tabcolsep}{2.5pt}
\begin{tabular}{@{}lrrrrrr@{}}
\toprule
 & \multicolumn{6}{c}{Change vs.\ defaults (\%), mean} \\
\cmidrule(l){2-7}
 & \multicolumn{2}{c}{Multi-agent} & \multicolumn{2}{c}{Chat} & \multicolumn{2}{c}{Long doc.} \\
\cmidrule(lr){2-3}\cmidrule(lr){4-5}\cmidrule(l){6-7}
Flag & Def.\,$\uparrow$ & 2~GiB\,$\uparrow$ & Def.\,$\uparrow$ & 2~GiB\,$\uparrow$ & Def.\,$\uparrow$ & 2~GiB\,$\uparrow$ \\
\emph{Defaults (tasks/s)} & \emph{0.810} & \emph{0.390} & \emph{7.087} & \emph{3.264} & \emph{0.636} & \emph{0.373} \\ %
\midrule
Seq.\ limit 32 & $-$100$^\dagger$ & $-$10.8 & $-$100$^\dagger$ & $-$4.3 & $+$0.7 & \textbf{$+$0.4} \\ %
Seq.\ limit 1024 & $-$0.2 & $-$0.2 & 0.0 & $-$0.7 & $+$0.2 & $-$1.0 \\
Batch tokens 1k & $-$2.0 & $-$0.1 & $-$0.4 & $-$0.4 & \textbf{$+$12.8} & $-$1.0 \\
Batch tokens 16k & $+$0.5 & $-$0.1 & $+$0.4 & $-$1.1 & $-$3.0 & $-$2.9 \\
No chunked prefill & $-$0.1 & $-$0.5 & $-$0.1 & $-$1.2 & $-$3.8 & $-$2.7 \\
No prefix caching & $-$100$^\dagger$ & $-$100$^\dagger$ & $-$20.4 & $-$16.8 & $+$2.0 & $-$1.7 \\ %
Long-prefill limit 2k & \textbf{$+$1.2} & \textbf{$+$0.1} & \textbf{$+$1.6} & \textbf{$+$0.5} & $+$2.0 & $+$0.3 \\
\bottomrule
\end{tabular}
\par\vspace{2pt}
\parbox{\columnwidth}{\footnotesize $^\dagger$Zero goodput, because the setting fails at the lowest tested rate. The long-document gain of batch tokens 1k lies within one grid step. Bold marks the best setting per column.}
\end{table}

\label{sec:q2}\noindent\textbf{Engine flags (Q2).} Engine flags, the first knob an operator reaches for, do not raise goodput under KV-cache pressure (Table~\ref{tab:flags}). %
None of the tested flags reduces the number of KV blocks a task holds, and in the memory-bound regime KV blocks are the limit. %

Without prefix caching, goodput on our tasks is zero with both caches (Table~\ref{tab:flags}), and a sequence limit of 32 is too low for tasks that run four worker calls at once. %

\takeaway{2}{No engine flag we tested recovers the goodput lost to KV-cache pressure, and the two settings with the largest effects both reduce goodput.} %

\begin{figure}[t]
\centering %
\includegraphics[width=\columnwidth]{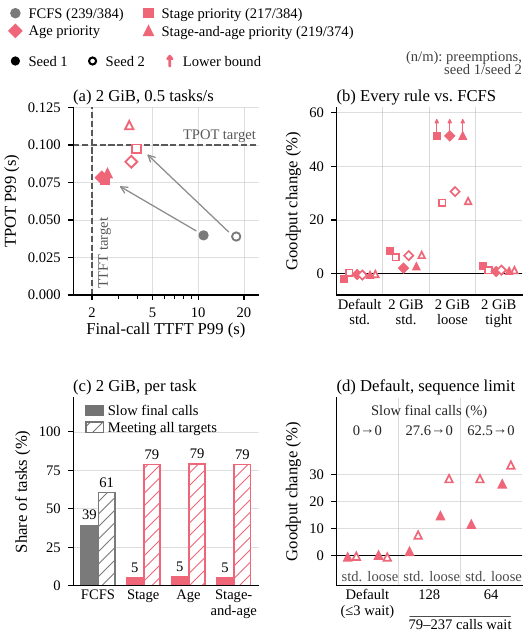}
\caption{\textbf{Priority changes which calls wait but does not reserve KV blocks.} Gamma arrivals.
At 0.5~tasks/s with the 2~GiB cache (a), priority cuts final-call TTFT P99 but roughly doubles TPOT P99. It raises goodput by over 8.5\% (b) only for loose targets. In panel (c), the share of tasks with a slow final call falls from 39\% to about 5\%.}
\label{fig:priority}
\end{figure}

\label{sec:q3}\noindent\textbf{Per-call priority (Q3).} Per-call priority, the second knob, reorders calls that wait in vLLM's queue, and in our tests it helps only when calls queue. %
With the default KV cache and default flags, vLLM's waiting queue holds at most 3 calls (Fig.~\ref{fig:priority}d). %
Setting the sequence limit to 64, however, creates a much longer queue. %
Stage-and-age priority then cuts the share of tasks with a slow final call from 62.5\% to 0\% and raises goodput. %

Under KV-cache pressure, a queue does form, and priority reduces the share of slow final calls but roughly doubles TPOT P99 (Fig.~\ref{fig:priority}a). %
With gamma arrivals and the standard targets, priority raises goodput by only 2\% to 8.5\% because TPOT P99 exceeds its target (Fig.~\ref{fig:priority}b). %

Under bursty arrivals, in contrast, priority shows no consistent goodput gain (Fig.~\ref{fig:policies}). %

\takeaway{3}{Per-call priority helps only when calls queue in vLLM. Even then, priority lowers final-call TTFT P99 but raises TPOT P99, because it reorders which calls wait without bounding how many tasks hold KV blocks.} %

%% file: sections/results2.tex
\begin{figure}[t]
\centering %
\includegraphics{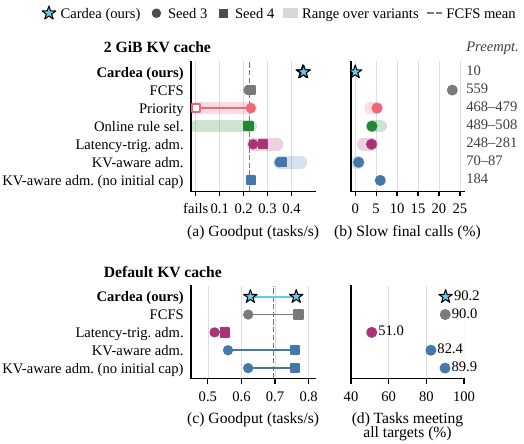}
\caption{\textbf{Only admission raises goodput under bursty arrivals.} Every knob shown cuts slow final calls under KV-cache pressure. With the 2~GiB cache, on the calibration seeds that set the cap, every load point up to 0.44 tasks/s passes with \MethodName and none of its final calls is slow. With the default cache, it matches FCFS.}
\label{fig:policies}
\end{figure}

\label{sec:q4}\noindent\textbf{Online rule selection (Q4).} Online rule selection does not consistently raise goodput under KV-cache pressure (Fig.~\ref{fig:policies}). %
No priority rule limits how many tasks hold KV blocks. Online rule selection also receives each task's reward only after its final call ends (Section~\ref{sec:controllers}). %

\takeaway{4}{In our tests, online rule selection shows no consistent goodput gain over the individual priority rules.} %

\label{sec:q5}\noindent\textbf{Admission at the client (Q5).} Under bursty arrivals, only admission raises goodput consistently (Fig.~\ref{fig:policies}). Per-call priority comes close to admission only in the share of slow final calls. %
\MethodName does at least as well as KV-aware admission in every panel of Fig.~\ref{fig:policies}.\looseness=-1

\begin{figure*}[t]
\centering %
\includegraphics[width=\textwidth]{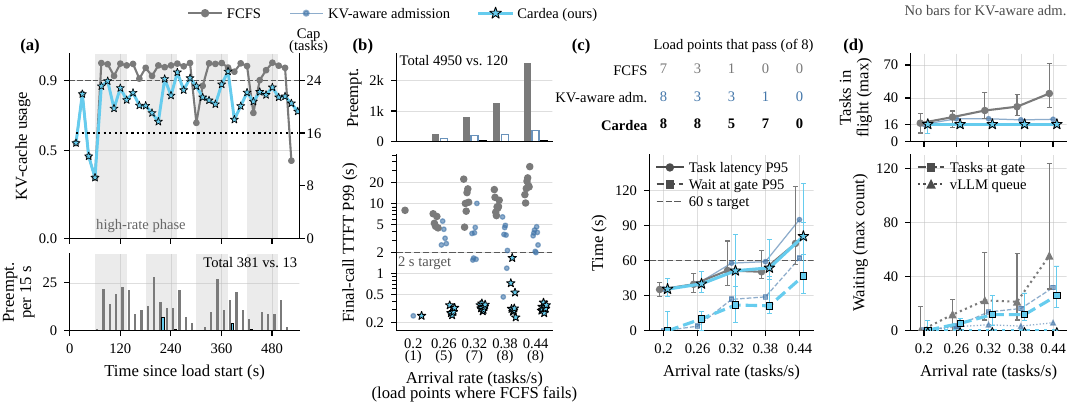}
\caption{\textbf{Tasks wait mainly at the gate, not inside vLLM.}
2~GiB KV cache, bursty arrivals. At one load point (a, 0.38~tasks/s), \MethodName keeps at most 16 tasks in flight, KV-cache usage stays mostly below 90\%, and preemptions fall from 381 to 13. At the load points where FCFS fails (b), \MethodName cuts preemptions from 4,950 to 120 and keeps final-call TTFT P99 under 2~s. It passes more load points, and the wait moves to the gate (c). \MethodName keeps at most 16 tasks in flight and at most one call in vLLM's waiting queue (d). In (c) and (d), lines show medians. Bars show the range, except for KV-aware admission.}
\label{fig:mechanism}
\end{figure*}

Admission protects the final call because the running calls of a task in flight hold KV blocks and its final call will need more. A task waiting at the gate adds no demand (Fig.~\ref{fig:mechanism}).
Consider the load points where FCFS fails (Fig.~\ref{fig:mechanism}b). \MethodName reduces preemptions from 4,950 to 120. KV-aware admission reduces the same count to 935. Final-call TTFT P99 stays below 2~s with \MethodName and ranges from 4.5 to 34~s with FCFS. %

\begin{table}[t]
\centering
\caption{\textbf{Load points passed by each policy.} Each cache size has 15 load points.}
\label{tab:caps}
\footnotesize
\setlength{\tabcolsep}{3pt}
\begin{tabular}{@{}lrrrrr@{}}
\toprule
Policy & 2~GiB & 4~GiB & 8~GiB & Default & Worst$^{a}$ \\
\midrule
\multicolumn{6}{@{}l}{\emph{Our method}} \\
\MethodName & \textbf{10} & \textbf{13} & \textbf{12} & \textbf{6} & 0 \\
\multicolumn{6}{@{}l}{\emph{Baselines}} \\
FCFS (vLLM default) & 3 & 9 & \textbf{12} & \textbf{6} & -- \\
DRR~\cite{feng2026decoupling}, queueing-delay port & 3 & 9 & 5 & 1 & $-7$ \\
\multicolumn{6}{@{}l}{\emph{KV-aware admission}} \\
KV-aware adm.\ (ceiling start) & 7 & 11 & \textbf{12} & \textbf{6} & 0 \\
KV-aware adm.\ (start 16) & 6 & 12 & 10 & 5 & $-2$ \\
KV-aware adm.\ (no initial cap) & 6 & 10 & \textbf{12} & \textbf{6} & 0 \\
KV-aware adm.\ (2~s period) & 3 & 9 & \textbf{12} & \textbf{6} & 0 \\
\multicolumn{6}{@{}l}{\emph{Hand-set cap, not resized}} \\ %
Hand-set cap 16 & \textbf{10} & 7 & 3 & 1 & $-9$ \\
\bottomrule
\end{tabular}
\par\vspace{2pt}
\parbox{\columnwidth}{\footnotesize Bold marks the best per column. $^{a}$Load points passed minus those of FCFS, at the policy's worst cache; 0 means never below FCFS.}
\end{table}

Fewer preemptions let a task in flight run almost without stalls. %
Over all rates, \MethodName removes 97\% of preemptions.
Summed across a task's calls, the wait for first tokens inside vLLM falls by over 90\%. As a result, the task spends up to 39\% less time inside vLLM.
The wait at the gate offsets the time saved inside vLLM. At the two highest rates, the mean time from arrival to the final call's first token rises by at most 7.2\%.

vLLM also recomputes fewer prompt tokens, while throughput stays within 3\% of FCFS's. At the highest rate, vLLM processes 24\% more prompt tokens under FCFS than under \MethodName for the same tasks, because it recomputes those tokens after a preemption or eviction of a cached prefix.

The gain in tasks meeting all targets thus comes from the final call, while the share meeting the task-latency target remains close to that under FCFS.
Across all rates, 99.9\% of tasks with \MethodName meet the final-call TTFT target, compared with 68.1\% under FCFS.
The task-latency target is met by 88.3\% of tasks with \MethodName and 89.8\% under FCFS.
The median time from arrival to the final call's first token also stays within 3~s of FCFS at every rate.

Of the two admission controllers, latency-triggered admission improves goodput less than KV-aware admission under KV-cache pressure and lowers goodput with the default KV cache. %
The number of waiting calls and TPOT also rise when the GPU is merely busy and KV blocks remain free. Latency-triggered admission then keeps the cap well below the number of tasks vLLM could serve. %

KV-aware admission needs a binding initial cap because the first burst arrives before the controller observes any preemptions. %
With no initial cap, KV-aware admission raises goodput by at most 0.01~tasks/s (Fig.~\ref{fig:policies}). %
In the main results, KV-aware admission's cap $c$ ranges from 5.6 to 27.2 tasks before rounding down, and it differs from its starting value in two thirds of control periods.
With a 2~s control period, KV-aware admission reacts to short preemption spikes. Its cap then falls as low as 2 tasks, yet vLLM still preempts about five times as many calls as it does with the 15~s period.
As a result, it passes no more load points than FCFS (Table~\ref{tab:caps}).

For the 7B model, we observe no KV-cache pressure with vLLM's default cache. Starting KV-aware admission at 16 delays tasks early in each burst and lowers the share of tasks meeting all targets (Fig.~\ref{fig:policies}). %

\takeaway{5}{Admission moves most of the wait out of vLLM, to a gate where a waiting task holds no KV blocks. With \MethodName, vLLM makes 97\% fewer preemptions.} %

\label{sec:q6}\noindent\textbf{Other workloads and cache sizes.} We also made the comparison with longer windows, and in 20 settings that each change one part of the setup (Fig.~\ref{fig:generality}).
Counting the wait at the gate, \MethodName raises the share of tasks meeting all targets in every starred row (Fig.~\ref{fig:generality}b). KV-aware admission raises this share in every row except 8~GiB.
On the main workload, KV-aware admission cuts the share of slow final calls from 32\% to 3\%.
For the share of tasks meeting all targets, \MethodName gains 20.5 percentage points over FCFS and KV-aware admission gains 13.1.
The 95\% CI of \MethodName's gain is 17.3 to 23.6 points.

\MethodName's gain in the share of tasks meeting all targets holds for every task-latency target from 45 to 120~s and grows with the target.
At a 30~s task-latency target, \MethodName has no advantage over FCFS on this measure.

Adding KV-aware admission to stage-and-age priority reduces the share of slow final calls to 0.9\% (Fig.~\ref{fig:generality}).
The combined policy also doubles the number of load points passed relative to stage-and-age priority alone, from 3 to 6.

We next resize \MethodName's cap for each cache by the sizing rule and compare policies (Table~\ref{tab:caps}). \MethodName passes at least as many load points as every other tested policy at each cache size.
With the 4~GiB cache, where we never tuned the rule, \MethodName passes 13 load points, the most of any policy.
With the 2~GiB cache, of the caps tested, the rule's cap of 16 passes the most load points, and a cap 25\% larger passes no more than FCFS (Fig.~\ref{fig:capsize}a).
With the default cache, a hand-set cap of 16 leaves vLLM underused and passes one of 15 load points.
Under gamma arrivals and sharp bursts with the default cache, KV-aware admission ties FCFS.

\noindent\textbf{Less headroom also lowers task latency.} A cap of 20 lowers mean task latency below FCFS's, by 7\% at 0.44~tasks/s, while cutting slow final calls by three quarters.

With the 2~GiB cache, a policy that rejects excess tasks on arrival passes 3 of 15 load points. SALT uses this approach for sessions~\cite{dai2026salt}.

A hand-set cap also stops helping when fan-out varies (Fig.~\ref{fig:capsize}).
With mixed fan-out, a hand-set cap of 16 ties FCFS in load points passed, whereas \MethodName, which counts each task by its fan-out, nearly doubles the load points passed.
With mixed fan-out and unchanged parameters, KV-aware admission (ceiling start) cuts the share of slow final calls from 34\% to 3.1\%.
Likewise, with a 2,048-token prefix per task instead of one shared prefix, it cuts that share from 58\% to 12\%.

Our client-side port of DRR~\cite{feng2026decoupling} uses queueing delay to decide when to release calls. This signal rises only after calls begin to wait.
As a result, this port passes no more load points than FCFS and has a higher share of slow final calls at 2~GiB (43\% versus 32\% for FCFS). %

\takeaway{6}{Under KV-cache pressure, admission cuts slow final calls in every setting we tested. With its cap set by the sizing rule, \MethodName passes at least as many load points as any other policy at every cache size in Table~\ref{tab:caps}.}

\label{sec:q7}\noindent\textbf{14B models with the default KV cache.} Under FCFS, vLLM recorded an average of 117 preemptions per load point for Qwen 14B and 129 for phi-4. With \MethodName, we observed no preemptions and no slow final calls on either model (Fig.~\ref{fig:generality}a). \MethodName also passed more load points on both models.

\takeaway{7}{Without an emulated cache limit, on two 14B models, \MethodName removes all preemptions and raises the share of tasks meeting all targets by 22.2 and 15.4 points.}

%% file: sections/related.tex
\section{Related Work}\label{sec:related}

LLM serving engines manage the KV cache, batching and call order for independent calls~\cite{kwon2023efficient,yu2022orca,agrawal2024sarathiserve}. None of these engines models a task whose final call needs memory after its workers finish.
Other systems modify, replace or wrap the engine so that it knows which calls belong to the same agent. These systems use that information to schedule, cache or route the calls~\cite{lin2024parrot,tan2025teola,li2025continuum,ni2027topas,yang2025justitia,bian2025tokencake,wadlom2026efficient,chen2025kairos,luo2026agentix}.
Justitia orders the worker calls of whole multi-agent tasks by a memory-based cost, but it reorders them inside the engine rather than making tasks wait outside~\cite{yang2025justitia}.

A separate line of work bounds the work in flight from outside the engine (load control), the classic cure for thrashing~\cite{denning1968thrashing,heiss1991adaptive,schroeder2006determine}.
MARS brings this lesson to agents, with an admission controller outside the engine and a scheduler inside a modified vLLM, about 5,000 lines in all. MARS controls admission at the job level. It sizes each job by its input prefix and schedules the calls within a job as independent units.
It also reports results only per job and tests its controller only with an engine-side scheduler. These results do not isolate final-call stalls or the effect of admission on an unmodified engine~\cite{wang2026mars}.
\begin{figure}[t]
\centering
\includegraphics[width=\columnwidth]{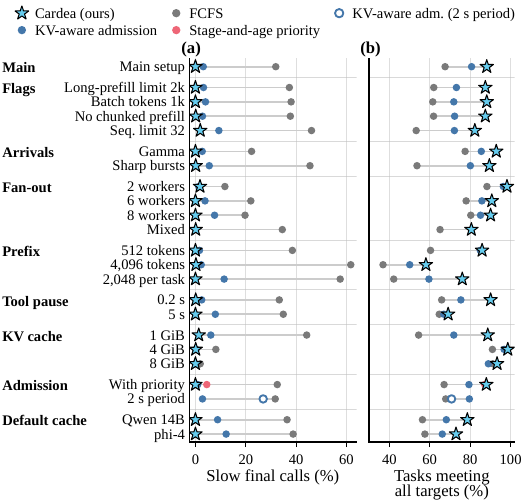}
\caption{\textbf{\MethodName removes most slow final calls under KV-cache pressure.} (a)~Share of tasks whose final call takes more than 2~s to produce its first token. (b)~Share of tasks meeting all three targets. In all 22 starred settings, \MethodName keeps slow final calls at or below 1.9\% and has the highest share of tasks meeting all targets.}
\label{fig:generality}
\end{figure}
\begin{figure}[t]
\centering
\includegraphics{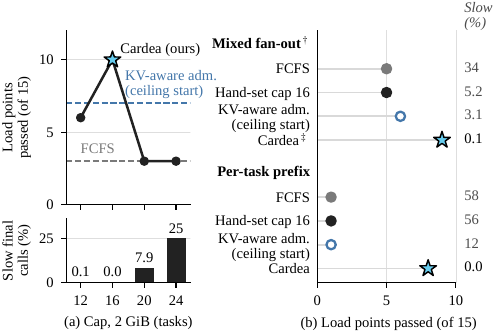}
\caption{\textbf{The sizing rule's cap passes the most load points.} (a)~Raising the cap from 16 to 20 reduces the number of passing load points to 3, the same as FCFS. (b)~With mixed fan-out, a hand-set cap of 16 and FCFS each pass five load points. \MethodName passes nine. $^{\dagger}$Tasks with 2 to 8 workers. $^{\ddagger}$Weights each task by its estimated footprint relative to a four-worker task.}
\label{fig:capsize}
\end{figure}

Recent agent-serving systems already admit agents, sessions or programs by their KV-cache usage, but all except MARS serve agents that issue one call at a time.
CONCUR adjusts the number of active agents based on KV-cache usage for offline batch jobs on unmodified SGLang~\cite{chen2026concur}.
ThunderAgent pauses programs whose context exceeds the KV cache size~\cite{kang2026thunderagent}. Basin, CARTA and Tandem pair admission with modified engines~\cite{lu2026cache,shi2026carta,namboori2026tandem}.

Three further works leave vLLM unmodified, as we do, but none limits the number of multi-agent tasks in flight based on KV-cache usage.
SALT sizes an admission limit for sessions from their KV footprints.
It rejects excess sessions at their first request, because queueing them would turn a transient overload into a lasting backlog~\cite{dai2026salt}.
We queue excess tasks, because each is a user request that should finish.

DRR uses queueing delay to decide when to release sequential agents' turns~\cite{feng2026decoupling}.
Finally, Varshney and Kotra admit or reject whole multi-agent tasks by a deadline test~\cite{varshney2026tasklevel}.
Neither queueing delay nor the deadline test measures the number of free KV blocks, whose shortage makes vLLM preempt calls.
In our tests, latency-triggered admission allows too many tasks to enter under KV-cache pressure. It results in at least 2.8 times as many preemptions as KV-aware admission (Fig.~\ref{fig:policies}).

Configuration tuners set engine flags for single-call requests~\cite{cheng2025scoot,santavas2026optikit,atinafu2026improving}, whereas we find that most tested flags have little effect on goodput under pressure. %
ACAAS finds that vLLM's per-call priority matches FCFS in goodput on two-turn agent requests~\cite{barigidad2026acaas}.
The tuners and bandit methods we draw on assume immediate feedback~\cite{zhang2021restune,zhang2019warm}, but a task's reward arrives only after its final call. %

Table~\ref{tab:related} lists the closest studies. None of the studies we found compares engine flags, per-call priority, online rule selection and admission side by side on one unmodified engine against latency targets.

%% file: sections/conclusion.tex
\section{Conclusion}\label{sec:concl}

When the KV cache runs short, vLLM stalls the final calls of multi-agent tasks.
Our key insight is that where a task waits matters under KV-cache pressure, because a task waiting at the client holds no KV blocks.
\MethodName therefore caps the number of tasks in flight by making new tasks wait at the client, without modifying vLLM.
Per-call priority, by contrast, frees no KV blocks, so it leaves a tail of slow final calls that admission largely removes. %

Under bursty arrivals, \MethodName raises the share of tasks meeting all latency targets by an average of 20.5 percentage points over FCFS across eight seeds.
\MethodName cuts vLLM's preemptions by 97\%, so a task in flight spends up to 39\% less time inside vLLM. %

\MethodName sets its cap from the KV cache size and each task's KV footprint, which the client estimates using vLLM's metrics.
When fan-out varies, \MethodName needs to know the number of workers as each task arrives.
We could remove this requirement by admitting the planner first and then admitting its workers once the planner determines their number.

Our results suggest that operators of vLLM under KV-cache pressure should limit the number of tasks in flight before tuning anything else.
For vLLM's developers, tagging each call with its task could help vLLM reserve KV blocks for each task's final call.